\documentclass[12pt]{article}

\usepackage{amsmath}
\usepackage{amssymb}
\usepackage{amsthm}
\usepackage{booktabs}
\usepackage{caption}
\usepackage{geometry}
\usepackage[numbers,sort&compress]{natbib}
\usepackage{hyperref}
\usepackage{listings}
\usepackage{needspace}
\usepackage{placeins}
\usepackage{xcolor}

\newtheorem{lemma}{Lemma}
\newtheorem{corollary}{Corollary}

\newcommand{\strX}{X\mkern-1.5mu}
\newcommand{\strY}{Y\mkern-1.5mu}

\lstdefinestyle{algorithm}{
  basicstyle=\ttfamily\small,
  numbers=left,
  numberstyle=\tiny,
  numbersep=8pt,
  frame=single,
  breaklines=true,
  tabsize=2,
  keepspaces=true,
  showstringspaces=false,
  commentstyle=\color{gray},
  keywordstyle=\bfseries,
  aboveskip=18pt,
  belowskip=18pt,
}

\begin{document}

\title{An \ensuremath{O(N)} bit-parallel algorithm for the unrestricted Damerau-Levenshtein distance}

\author{Heikki Vesalainen\thanks{Work carried out at: TrademarkNow Oy, Mikonkatu 15 A, 00100 Helsinki, Finland (subsidiary of Corsearch Inc). Technical report, revision 2026-12-31. \href{https://doi.org/10.5281/zenodo.25814314}{doi:10.5281/zenodo.25814314}.}\\
\small Corsearch Inc, Helsinki, Finland\\
\small \href{mailto:heikki.vesalainen@gmail.com}{heikki.vesalainen@gmail.com}}
\date{}

\maketitle

\begin{abstract}
A bit-parallel algorithm for computing the unrestricted
Damerau-Levenshtein edit distance that runs in $O(N)$ time for a query string of length $M \leq W$,
where $W$ is the processor word width and $N$ is the unbounded length of the database string.
The algorithm improves on the state-of-the-art $O(M \cdot N)$ time
complexity by exploiting 64-bit CPU word-level parallelism to process
all $M$ pattern positions simultaneously.
The paper provides a proof of correctness through four lemmas
establishing when transpositions need to be considered, and benchmarks
demonstrating speedups of up to 65.7$\times$ over the reference
$O(M \cdot N)$ implementation on an Intel Core Ultra~7 258V processor.
\end{abstract}


\section{Background}

\subsection{Damerau-Levenshtein edit distance}

The Damerau-Levenshtein edit distance (Damerau-distance) is a measure
for the difference between two letter strings measured in the minimum
number of edits that must be performed to transform the first string
into the second. The allowed edits are:
\begin{itemize}
  \item Inserting one letter
  \item Deleting one letter
  \item Changing one letter to another
  \item Transposing two adjacent letters
\end{itemize}

In the restricted version of the Damerau-Levenshtein (also called the
\emph{optimal string alignment} distance), the transposition is only
allowed for a pair of letters that is adjacent in both strings before
any insertions or deletions. In the unrestricted version of the
algorithm, the transposition can be preceded by deletions or followed
by insertions. The original Levenshtein algorithm, on the other hand,
didn't allow transpositions at all.

For example, the difference between the strings CORSEARCH and KRSAERCH
could be expressed as the following edits:
\begin{enumerate}
  \item CRSEARCH: deleted the O
  \item KRSEARCH: changed the initial C to K
  \item KRSAERCH: transposed EA
\end{enumerate}

This would be counted as three edits and hence we would say the
distance between the two strings is~3. In this example, the EA~$\to$~AE
transposition could be done without any deletions or insertions between
the letters.

However, consider the example FOUND vs.\ FNOD, here the transposition
of ON~$\to$~NO cannot be done before the intervening U has been deleted.
This means the restricted and the unrestricted versions yield a different
score. Below is the comparison of how the restricted and the unrestricted
version would see the edits.

\begin{center}
\begin{tabular}{ll}
\hline
\textbf{Restricted version} & \textbf{Unrestricted version} \\
\hline
FUND: deleted O   & FOND: deleted U \\
FND: deleted U    & FNOD: transposed ON \\
FNOD: inserted O  & \\
\emph{Number of edits: 3} & \emph{Number of edits: 2} \\
\hline
\end{tabular}
\end{center}

The original Levenshtein algorithm and the unrestricted
Damerau-Levenshtein are metric, i.e., they meet the following three
conditions:
\begin{enumerate}
  \item $d(A,B) = 0 \Leftrightarrow A = B$
  \item $d(A,B) = d(B,A)$
  \item $d(A,C) \leq d(A,B) + d(B,C)$
\end{enumerate}

However, the restricted Damerau-Levenshtein does not fulfil the third
condition, the triangle inequality, and hence it is not a metric.

A na\"{i}ve implementation of the Damerau-Levenshtein has a running-time
of $O(M \cdot N \cdot \min(M,N))$, but using a more sophisticated
algorithm following the idea by \cite{Wagner1975} the algorithm can be
rewritten to run in $O(M \cdot N)$ time.

The algorithm presented in this paper implements the unrestricted
Damerau-Levenshtein distance in $O(N)$ time for a fixed query string of length~$M$.

\subsection{Bit-level parallelism}

A general implementation of the Damerau-Levenshtein algorithm is usually
done using a memory array of size $M \cdot N$ for storing the intermediate
results and computing those results in two nested loops, one looping
through the characters of the first string (of length~$M$), and another
one looping through the second string (of length~$N$). At each step of
the algorithm, a decision is made about the score for one of the
$M \cdot N$ letter pairs based on whether the compared letters are the
same or not.

An algorithm using the methods of bit-level parallelism, or bit
parallelism for short, would instead use the bits of a CPU register to
represent a state machine on which several states are operated at the
same time using primarily bit-wise operations. Hence a bit-parallel
algorithm can cut the number of steps required to execute an algorithm
by the width~$W$ of the available processor word, allowing for an
algorithm that has a running time of $O(\lceil M/W \rceil \cdot N)$.

The algorithm presented in this paper exploits the idea of bit-level
parallelism to provide a method by which comparing a query string of length $M \leq W$ against a database string of any length~$N$ can be done in $O(N)$
time. This is a clear speed-up compared to the state of the art, which
is $O(M \cdot N)$.

\section{Prior work}

The present algorithm builds on the previous ideas presented by Gene
Myers and Heikki Hyyr\"{o}. Myers introduces in \cite{Myers1999} the
idea of using bit-parallelism for computing the edit distance between
two strings. In his paper he shows how to implement the
Levenshtein-algorithm as a bit-parallel version.

\begin{lstlisting}[style=algorithm,
  caption={Adaptation of the algorithm of Myers for calculating the
  Levenshtein distance between the strings $p$ of length $m \leq W$
  and $t$ of length $n$ (not restricted), where $W$ is the bit width
  of the available CPU registers.},
  label=lst:myers]
Precompute peq[s] as peq[s](i) := (p_i = s)
vp = -1  // all bits set
vm = 0
score = m
for j = 1, 2, 3, ..., n do
  eq = peq[t_j]
  vx = eq | vm
  hx = (((eq & vp) + vp) ^ vp) | eq
  hp = vm | ~(hx | vp)
  hm = vp & hx
  if hp & (1 << (m-1)) then
    score += 1
  else if hm & (1 << (m-1)) then
    score -= 1
  hp = (hp << 1) | 1
  vp = (hm << 1) | ~(vx | hp)
  vm = hp & vx
\end{lstlisting}

In the Myers algorithm, \texttt{peq} is a look-up table from the
alphabet of $p$ and $t$ to a vector having a bit set at every position
where the pattern~$p$ has the corresponding letter. Bit vectors
\texttt{hp} and \texttt{hm} together represent the \emph{horizontal
delta vector's} plus and minus components, and respectively \texttt{vp}
and \texttt{vm} for the vertical case. The vectors \texttt{vx} and
\texttt{hx} form the \emph{X-factor}. See \cite{Myers1999} for the
explanation and proof of the algorithm.

It should be noted that the algorithm proposed by Myers is for searching
an approximate substring~$p$ from a longer string~$t$ and stopping at
the first occurrence that is within~$k$ edits of the pattern. The above
adaptation removes this stopping condition and modifies line~15 to add
the insertion cost (\texttt{|1}), making it compute the Levenshtein
distance between the strings $p$ and~$t$.

Hyyr\"{o} analyses the work of Myers in \cite{Hyyro2001}, and builds on
his work to introduce a bit-parallel version of the restricted
Damerau-Levenshtein algorithm for approximate string matching in
\cite{Hyyro2003} and \cite{Hyyro2005}.

In the final version of 2005, Hyyr\"{o} had two modifications with
respect to the original algorithm by Myers. The vertical and horizontal
\emph{X-factor} \texttt{vx} and \texttt{hx} on Listing~\ref{lst:myers}
rows~7--8 are replaced by a \emph{diagonal zero delta} bit vector
\texttt{d} and a new \emph{match or transposition} vector \texttt{tc}
is introduced.

The central change of the algorithm is to define the condition on which
a transposition is possible in the restricted case on row~9.

\Needspace{24\baselineskip}
\begin{lstlisting}[style=algorithm,
  caption={Adaptation of the algorithm of Hyyr\"{o} for calculating
  the restricted Damerau-Levenshtein distance.},
  label=lst:hyyro]
Precompute peq[s] as peq[s](i) := (p_i = s)
vp    = -1  // all bits set
vm    = 0
eq_1  = 0
tc    = 0
score = m
for j = 1, 2, 3, ..., n do
  eq = peq[t_j]
  tc = eq | (((~tc & eq) << 1) & eq_1)
  d  = (((tc & vp) + vp) ^ vp) | tc | vm
  hp = vm | ~(d | vp)
  hm = vp & d
  if hp & (1 << (m-1)) then
    score += 1
  else if hm & (1 << (m-1)) then
    score -= 1
  hp = (hp << 1) | 1
  vp = (hm << 1) | ~(d | hp)
  vm = hp & d
  eq_1 = eq
\end{lstlisting}

\section{The unrestricted bit-parallel Damerau-Levenshtein algorithm}

To be able to implement the unrestricted version of the algorithm, it
is important to understand when a transposition would yield the lowest
score.

\begin{lemma}
\label{lem:1}
Let $a \neq b$ be two characters, and let $D$, $I$ be two strings
containing neither $a$ nor $b$ (see Lemma~\ref{lem:2} for the case
where they are contained). Consider the subproblem of transforming
$aDb$ into $bIa$.

A transposition needs to be considered only when $|D|=0$ or $|I|=0$.
When both $|D|>0$ and $|I|>0$, the transposition cost is never
strictly cheaper than the cost achievable using only substitutions,
insertions, and deletions.
\end{lemma}

\begin{proof}
The cost of the transposition path is: delete all of $D$ (cost $|D|$),
transpose the now-adjacent $a$ and $b$ (cost~1), then insert all of $I$
(cost $|I|$), giving a total of $1 + |D| + |I|$.

The cost of the non-transposition path is at most
$2 + \max(|D|, |I|)$: substitute the leading $a$ for $b$ (cost~1),
align the middle section optimally --- at most $\max(|D|, |I|)$
operations in the worst case where $D$ and $I$ share no characters,
by substituting $\min(|D|, |I|)$ characters and deleting or inserting
the remaining $\bigl||D| - |I|\bigr|$ --- then substitute the trailing
$b$ for $a$ (cost~1).

For the transposition to be strictly cheaper we would need:
\[
  1 + |D| + |I| < 2 + \max(|D|, |I|)
\]
which simplifies to:
\[
  \min(|D|, |I|) < 1
\]
Since $|D|$ and $|I|$ are non-negative integers, this holds if and only
if $\min(|D|, |I|) = 0$. Therefore, when both $|D| > 0$ and $|I| > 0$,
the transposition path is never strictly cheaper than the
non-transposition path.
\end{proof}

\begin{lemma}
\label{lem:2}
When there are multiple transpositions possible in the same substring,
the most local one --- that is, the one with the fewest intervening
deletions or insertions --- yields the lowest score.
\end{lemma}

\begin{proof}
The case can be expressed as the distance between $aDb$ and $ba$, where
$D$ contains either $a$ or $b$.

\textbf{Case~1: $D$ contains $b$.}
Write $D = HbT$, thus we are concerned with the distance between
$aHbTb$ and $ba$. The length $|D| = |HbT| = |H| + |T| + 1$, where
both $H$ and $T$ are possibly empty.

Using the transposition rule for the first and final letters, deleting
$D$, the edit distance is $|D|+1 = |H|+|T|+2$. However, the same is
true for the more local transposition, which yields the same score
after deleting the intervening $H$ and the trailing $Tb$.

\textbf{Case~2: $D$ contains $a$.}
This is fully symmetric with Case~1 and the result is the same.

Hence, we can always consider just the most local transposition of
several possible transpositions in the same substring.
\end{proof}

\begin{lemma}
\label{lem:3}
A transposition yields the lowest score only if the transposed
characters are not the same (i.e., no match).
\end{lemma}

\begin{proof}
Consider an edit where this would not be the case: $aDa \to aa$, where
$D$ is any string not containing $a$. This can be written as: delete
$D$ to get $aa$, at cost $|D|$. However, using the definition of the
transposition, the cost of this would be $|D| + 1$, which is higher.
Hence the case should not be considered a transposition. Similarly for
the reverse case using insert in place of delete.
\end{proof}

\begin{lemma}
\label{lem:4}
Two adjacent transpositions sharing a position yield the same score as
using only inserts and deletes.
\end{lemma}

\begin{proof}
Consider the distance between $a\strX b\strY c$ and $cab$. Using two
transpositions sharing position~$b$:
\begin{itemize}
  \item delete $Y$ to get $a\strX bc$, cost $|Y|$
  \item delete $X$ to get $abc$, cost $|X|$
  \item transpose $bc$ to get $acb$, cost~1
  \item transpose $ac$ to get $cab$, cost~1
\end{itemize}
The total cost is $|X| + |Y| + 2$. The same cost is achieved without
transpositions:
\begin{itemize}
  \item delete $Y$ to get $a\strX bc$, cost $|Y|$
  \item delete $X$ to get $abc$, cost $|X|$
  \item delete $c$ to get $ab$, cost~1
  \item insert $c$ to get $cab$, cost~1
\end{itemize}
Since any two adjacent transpositions sharing a position can be
relabelled by renaming the characters and swapping the roles of
insertions and deletions, all such cases are symmetric to the one
shown. Therefore two adjacent transpositions sharing a position never
yield a strictly lower score than inserts and deletes alone.
\end{proof}

\begin{corollary}
From Lemma~\ref{lem:1}, we only need to consider transpositions where
$\min(|D|, |I|) = 0$, i.e.\ either $|D| = 0$ (no deletions between
the transposed pair) or $|I| = 0$ (no insertions between the transposed
pair). From Lemmas~\ref{lem:2}, \ref{lem:3}, and~\ref{lem:4}, we can
say that we should not consider cases where there is a match at any
point within the transposition or the start of the substring was part
of an earlier transposition.

From all of the Lemmas~\ref{lem:1}--\ref{lem:4} together, we have that
for any pair of strings $\strX aDb$ and $\strY bIa$, where $X$ and $Y$ are any
strings of any length, $a \neq b$ are two characters, and $D$ and $I$
are two strings not containing $a$ or $b$, for which
$\min(|D|, |I|) = 0$, the edit distance $d$ if the transposition
between $a$ and $b$ is to be used, is
\[
  d(\strX aDb,\; \strY bIa) = d(X, Y) + 1 + \max(|D|, |I|).
\]
This follows directly from Lemma~\ref{lem:1}: since
$\min(|D|, |I|) = 0$, the transposition itself costs $1 + \max(|D|, |I|)$.
Adding the optimal cost $d(X, Y)$ to reach the start of the
transposition gives the total above.
\end{corollary}

The presented algorithm modifies the Hyyr\"{o} algorithm in
Listing~\ref{lst:hyyro} by removing the \texttt{tc} bit vector,
changing the definition of the \emph{diagonal zero delta} vector
\texttt{d}, and introducing a \emph{transposition after deletes} bit
vector \texttt{txd} and \emph{transposition before inserts} bit vector
\texttt{txi}, which are combined to be a \emph{transposition allowed}
bit vector \texttt{tx}. Note that \texttt{tx} and \texttt{txi} on
lines~10 and~11 refer to the values carried from the end of the
previous iteration, analogous to \texttt{eq\_1} which carries the
previous iteration's \texttt{eq} via line~23.

In the following, row~$i$ refers to position~$i$ of the query string,
stored in the $i$-th lowest bit of each bit vector, and column~$j$
refers to position~$j$ of the database string.

Below we describe the computation of these vectors and explain how they
work.

\medskip
\texttt{txd = eq\_1 \& (((eq \& \textasciitilde tx) << 1) + (vp \& \textasciitilde(eq\_1 | eq)))}
\medskip

A transposition is enabled between two adjacent columns between rows
$i$ and $i-n$, when there is a match in the previous column at row~$i$
(bit vector \texttt{eq\_1}) and in the current column (\texttt{eq}) at
row $i-n$, where $n \geq 1$. Furthermore, the position in the previous
column at row $i-n$ must not have taken part in a previous transposition
(\texttt{\textasciitilde tx}).

Thus, the bit-vectors \texttt{eq\_1} and \texttt{(eq \& \textasciitilde tx)} will have a
bit set for the two ends of the transposition where \texttt{eq\_1} has
it on the row where the transposition's result should be recorded and
\texttt{(eq \& \textasciitilde tx)} has it on some row $n$ rows above that. To get
the transposition to be recorded, the latter needs to be
``transported'' to the result row.

If we would be only interested in adjacent transpositions without
deletions between the transposed pair (i.e., $n = 1$), then a simple
shift of one (\texttt{<< 1}) would suffice. However, when there are
deletions between the transposed pair, the rows are separated by
$n > 1$ rows, and a simple shift no longer suffices. Furthermore,
there could be several transpositions in the same column, each having
their own $n$.

The trick here is to use the binary addition to \emph{carry} the bit
from row $i-n$ to $i$ when the transposition would yield the lowest
score. From Lemma~\ref{lem:2}, we can say that neither of the
transposed characters should have a match in between the transposed
pair (\texttt{\textasciitilde(eq\_1 | eq)}) and furthermore, the vertical plus
vector (\texttt{vp}) should have a bit set for each intermediate
position. Hence \texttt{vp \& \textasciitilde(eq\_1 | eq)} yields a vector that
has the bits set to \emph{carry} the \texttt{(eq \& \textasciitilde tx) << 1}
result to the correct row.

On the other hand, \texttt{txi} works by keeping a
\emph{transposition-possible} bit up for a row.

\medskip
\texttt{txi = ((eq >> 1) \& \textasciitilde tx) | (txi \& hp)}
\medskip

The transposition-possible bit is kept on the row~$i$, where a
possible future match will trigger the transposition. A transposition
will be enabled in a future column, if in the current column there was
a match in the row below, that is on row $i+1$ (\texttt{eq >> 1}) and
there was no transposition in the current row~$i$
(\texttt{\textasciitilde tx}), or when a transposition has already been enabled
(\texttt{txi}), and the current column has a horizontal plus
(\texttt{hp}) to carry the bit forward.

Then, when handling the next column, \texttt{txi} is used for testing
if transposition is possible by computing:

\medskip
\texttt{(txi \& eq) << 1}
\medskip

That is, if row~$i$ has the \texttt{txi} bit set and a match, then
a transposition is possible on row~$i+1$.

The vectors \texttt{txd} and the previous iteration's \texttt{txi} are
then combined as the \emph{transposition allowed} bit vector \texttt{tx}
as

\medskip
\texttt{tx = txd | (txi \& eq) << 1}
\medskip

The complete algorithm is presented in Listing~\ref{lst:unrestricted}.

\begin{lstlisting}[style=algorithm,
  caption={The unrestricted bit-parallel Damerau-Levenshtein
  algorithm.},
  label=lst:unrestricted]
Precompute peq[s] as peq[s](i) := (p_i = s)
vp    = -1  // all bits set
vm    = 0
eq_1  = 0
tx    = 0
txi   = 0
score = m
for j = 1, 2, 3, ..., n do
  eq  = peq[t_j]
  txd = eq_1 & (((eq & ~tx) << 1) + (vp & ~(eq_1 | eq)))
  tx  = txd | (txi & eq) << 1
  d   = (((eq & vp) + vp) ^ vp) | eq | vm | tx
  hp  = vm | ~(d | vp)
  hm  = vp & d
  txi = ((eq >> 1) & ~tx) | (txi & hp)
  if hp & (1 << (m-1)) then
    score += 1
  else if hm & (1 << (m-1)) then
    score -= 1
  hp   = (hp << 1) | 1
  vp   = (hm << 1) | ~(d | hp)
  vm   = hp & d
  eq_1 = eq
\end{lstlisting}

The presented algorithm works for any query string whose length does
not exceed the width W of the widest processor register that supports
both bitwise operations and binary addition — typically 64 bits on
modern processors, or up to 512 bits with AVX-512. For natural
language applications this is more than sufficient. To support longer
query strings, one could investigate the block model (an adaptation of
the \emph{Four Russians} approach) described by \cite{Myers1999}.

\section{Experimental results}

The algorithm was benchmarked against the $O(M \cdot N)$ reference
implementation of \cite{Bard2007}, itself based on \cite{Wagner1975},
on random strings over an 8-symbol alphabet. The benchmark was run on
an Intel Core Ultra~7 258V using OpenJDK~21 on Scala~2.13, with 50 JVM
warm-up iterations and the median of 21 measured runs reported.

The results confirm the theoretical $O(N)$ behaviour of the bit-parallel
algorithm for fixed~$M$. For $N \geq 10{,}000$, the bit-parallel
throughput stabilises at approximately 200--225 million characters per
second regardless of~$M$, while the reference implementation's runtime
grows proportionally to both $M$ and $N$ as expected from
$O(M \cdot N)$.

The speedup over the reference implementation approaches the theoretical
maximum of $64\times$ at $M=64$ and large~$N$, reaching $65.7\times$
at $N=1{,}000{,}000$. For smaller~$M$ the theoretical maximum is~$M$,
since all $M$ pattern positions are processed in a single step,
giving expected speedups of $32\times$, $16\times$, and $8\times$ for
$M=32$, $M=16$, and $M=8$ respectively --- the measured speedups
approach and in some cases exceed these values at large~$N$, reflecting
additional cache and branch-prediction advantages of the bit-parallel
approach.

The benchmark results in Table~\ref{tab:results} show only the query
processing time. The one-time pattern preprocessing --- building the
\texttt{peq} character equality lookup table, an $O(M \cdot |\Sigma|)$
operation --- is performed once before the timing loop, reflecting the
intended use case where a single pattern is compared against a large
number of database strings. The preprocessing times are shown in
Table~\ref{tab:preproc} for each value of~$M$.

Note that preprocessing times in Table~\ref{tab:preproc} are reported
in microseconds~($\mu$s), while query processing times in
Table~\ref{tab:results} are reported in milliseconds~(ms), reflecting
the several orders of magnitude difference in scale.

\begin{table}[ht]
\centering
\caption{Benchmark results. Bit-parallel throughput in millions of
characters per second (Mch/s).}
\label{tab:results}
\begin{tabular}{rrrrrr}
\hline
$M$ & $N$ & Reference (ms) & Bit-parallel (ms) & Speedup & Throughput (Mch/s) \\
\hline
 8 &        100 &   0.003 &  0.001 &  4.9$\times$ & 183.8 \\
 8 &      1,000 &   0.024 &  0.005 &  4.7$\times$ & 196.3 \\
 8 &     10,000 &   0.415 &  0.045 &  9.3$\times$ & 223.1 \\
 8 &    100,000 &   4.520 &  0.451 & 10.0$\times$ & 221.9 \\
 8 &  1,000,000 &  32.420 &  4.726 &  6.9$\times$ & 211.6 \\
\hline
16 &        100 &   0.006 &  0.001 & 10.8$\times$ & 180.8 \\
16 &      1,000 &   0.045 &  0.005 &  9.5$\times$ & 212.6 \\
16 &     10,000 &   0.535 &  0.045 & 12.0$\times$ & 223.8 \\
16 &    100,000 &   5.804 &  0.461 & 12.6$\times$ & 217.1 \\
16 &  1,000,000 &  67.450 &  4.825 & 14.0$\times$ & 207.2 \\
\hline
32 &        100 &   0.011 &  0.001 & 17.6$\times$ & 162.6 \\
32 &      1,000 &   0.095 &  0.006 & 17.1$\times$ & 180.2 \\
32 &     10,000 &   1.082 &  0.049 & 22.3$\times$ & 205.8 \\
32 &    100,000 &  11.821 &  0.455 & 26.0$\times$ & 219.8 \\
32 &  1,000,000 & 152.735 &  4.668 & 32.7$\times$ & 214.2 \\
\hline
64 &        100 &   0.016 &  0.001 & 29.9$\times$ & 189.4 \\
64 &      1,000 &   0.189 &  0.006 & 32.4$\times$ & 171.1 \\
64 &     10,000 &   2.651 &  0.050 & 52.7$\times$ & 198.7 \\
64 &    100,000 &  26.514 &  0.494 & 53.7$\times$ & 202.5 \\
64 &  1,000,000 & 305.565 &  4.650 & 65.7$\times$ & 215.1 \\
\hline
\end{tabular}
\end{table}

\begin{table}[ht]
\centering
\caption{Pattern preprocessing times (bit-parallel algorithm).}
\label{tab:preproc}
\begin{tabular}{rr}
\hline
$M$ & Preprocessing ($\mu$s) \\
\hline
 8 & 0.215 \\
16 & 0.216 \\
32 & 0.248 \\
64 & 0.309 \\
\hline
\end{tabular}
\end{table}

\FloatBarrier

\section*{Use of generative AI}

Claude (Anthropic) was used during the preparation of this manuscript
to assist with proof review, \LaTeX{} typesetting, and benchmarking
code generation. All scientific content, mathematical proofs,
algorithm design, and conclusions are the work of the author. The
author takes full responsibility for the integrity of the published
work.


\end{document}